\documentclass{elsarticle}

\makeatletter
\def\ps@pprintTitle{%
 \let\@oddhead\@empty
 \let\@evenhead\@empty
 \def\@oddfoot{\centerline{\thepage}}%
 \let\@evenfoot\@oddfoot}
\makeatother

\journal{}

\usepackage{amsmath}
\usepackage{lscape}
\usepackage{color}

\begin{document}

\begin{frontmatter}

\title{Dynamic survival modelling of live-cell imaging data: time-varying effects of syntaxin on the residence time of insulin granules at the membrane}

\author[stat,nm]{Giuliana Cortese}
\author[stat,dei,hcmut]{Huong T.~Phan} 
\author[dei]{Fabio Scarpa} 
\author[uppsala,india]{Nikhil R.~Gandasi}
\author[uppsala]{Sebastian Barg}
\author[dei,pnc]{Morten Gram Pedersen\corref{corr}}

\cortext[corr]{Corresponding author. 
Department of Information Engineering,
	University of Padova, Via Gradenigo 6/b, I-35131 Padova, Italy.
Tel.: +39 049 827 7961.}
\ead{mortengram.pedersen@unipd.it}

\address[stat]{Department of Statistical Sciences,
      University of Padova, 
  	Padova,
	Italy }
\address[dei]{Department of Information Engineering,
	University of Padova, 
  	Padova,
	Italy     }
\address[hcmut]{Faculty of Applied Science,
	Ho Chi Minh City University of Technology (HCMUT), VNU-HCM, 
  	Ho Chi Minh City,
	Vietnam     }
\address[uppsala]{Department of Medical Cell Biology,
     Uppsala University, 
 	Uppsala,
	Sweden }
\address[india]{Department of Developmental Biology and Genetics,
     Indian Institute of Science, Bengaluru,
	India }
\address[nm]{Padua Center for Network Medicine,
      University of Padova, 
  	Padova,
	Italy }
\address[pnc]{Padova Neuroscience Center,
     University of Padova, 
 	Padova,
	Italy \\
	\emph{This work has been submitted to the IEEE for possible publication. Copyright may be transferred without notice, after which this version may no longer be accessible.} \vspace{-1cm} \ }

\begin{abstract}
Live cell imaging 
can simultaneously visualize protein kinetics
and the behavior of secretory granules 
as they approach, attach to (``dock") or detach (``undock") from the cell membrane. 
These processes underlie hormone secretion and neurotransmitter release and are disturbed in several diseases.
Current data analysis approaches do not exploit the rich temporal and spatial information in the data, and we show here how advanced statistical methods can provide insight into the dynamic effects of proteins on granule docking.
We analyzed live cell 
data 
of insulin secretory granules and 
the protein syntaxin.  Automatic image analysis  
 was used to extract 
individual docking and undocking events, as well as
dynamic, single-granule syntaxin levels,
from the movies. 
We adapted dynamic time-to-event analysis to account for the time-varying effect of syntaxin on the undocking rate 
and found that  
syntaxin has a significant stabilizing effect on the rate of undocking, in particular in the first minute after granules appear at the cell membrane. 
Our methodology extracts the dynamics of this time-varying effect, 
revealing how it evolves over time, which
remains hidden when simpler approaches are applied. 
Importantly, the conclusions are  robust to the choice of parameters in the image analysis algorithm, suggesting that automatic image analysis combined with advanced statistics are highly useful for analyzing live cell imaging movies.
\end{abstract}


\date{}

\end{frontmatter}


\section{Introduction}
Modern live-cell microscopy produces complex spatial and temporal data of dynamic processes controlling cell biology, and has produced important insight into physiological mechanisms in healthy and diseased cells. 
However,  much of the rich information provided by such data is currently ignored when analyzing the data, since modern and advanced statistical methods are rarely applied to such data. 
Also, frequently the raw data is processed manually providing datasets of limited size. 
Thus, appropriately adapted and new analytical methodologies could provide novel insight into cell biological mechanisms.

Cells use intracellular vesicles to transport and deliver biological material. For example, secretory vesicles (also known as granules) transport hormone or neurotransmitter molecules to the cell membrane where they are released to the extracellular space upon relevant stimulation. Before the granules release their content, in a process denoted exocytosis, they undergo a sequence of preparatory steps, starting with their \emph{docking} (attachment)  to the cellular membrane. 
Docking is a prerequisite for exocytosis, and disturbed vesicle docking has been suggested to be involved in diseases such as diabetes \citep{gandasi18} and neurological disorders \citep{dalfo04,buckmaster16}. 

Using total internal reflection fluorescence (TIRF) microscopy, which images events occurring in a layer of a few hundreds of nanometers beneath the cell membrane \citep{axelrod01}, individual fluorescently labelled vesicles can be followed as they approach and reach the membrane \citep{steyer97,toonen06,gandasi14}. 
The vesicles may then engage in stable docking or undergo \emph{undocking} where they leave the cell membrane and return deeper inside the cell. Such data thus provides information on 
the strength of the granule-cell membrane interaction via
the \emph{residence} or \emph{survival time} of the individual vesicles, and could therefore be studied with tools from statistical time-to-event (survival) analysis. In addition to granule dynamics, dynamic protein densities can also be followed, which provides insight into the role of proteins in docking. 

Traditionally, analysis of data on residence time has been done by simply dividing the granules into two populations (e.g.~``visitors" and ``docked") based on a somewhat arbitrarily chosen cut-point (e.g. residence time greater than 25 seconds) \citep{gandasi14}, and then confronting time-averaged proteins levels in the two groups for example with $t$-tests. 
More recently, we \citep{gandasi17} used survival analysis and hazard models to quantify time-constant effects of disease state
or time-averaged protein levels
on the rate of exocytosis, thus neglecting dynamics aspects. 
As we will show here, including the time-dependent information of the data into flexible survival regression models \citep{cortese10} permits quantification of the dynamic effect of proteins on  the undocking rate, or equivalently on the residence (survival) time.
More specifically, we will investigate the dynamic effect of syntaxin, which is a cell-membrane-resident protein involved both in docking and subsequent exocytosis of secretory granules \citep{gandasi14,toonen06,ohara07,vardar16,barg10}.

In order to apply the statistical methodology outlined above to the experimental TIRF microscopy data, preprocessing of the raw data using semi-automatic image analysis is necessary in order to get sufficiently large and reproducible datasets to be analyzed with the statistical models\ \citep{sebastian06}. 
For the case of TIRF imaging,  within each image (frame) of the movie, granules should be identified and the local amount of syntaxin at the individual granules should be quantified. Then, granules identified in  subsequent frames must  be linked to obtain the temporal dynamics of the granules.
Since the algorithm for image analysis involves setting certain parameters, e.g., threshold levels, it is opportune 
to ensure that the final conclusions based on the statistical analyses are robust to such human interventions at the pre-processing step. 
We therefore 
performed a careful 
analysis 
to assess the robustness of the findings: 
we investigated how the statistical results vary when the image analysis parameters are modified, and find that the conclusions are robust to the choices performed during image processing.

\section{Methods} \label{methods}
\subsection{Data description}
We analyze previously published data from insulin secreting INS-1 cells \citep{gandasi14}. Briefly, insulin-containing granules marked with the fluorescent protein neuropeptide-Y (NPY)-mCherry  were followed by live cell imaging in parallel with recordings of fluorescent syntaxin-1A-EGFP. 
The images were taken with a frequency of 1 Hz using total internal reflection fluorescence (TIRF) microscopy \citep{axelrod01}, which images fluorescent signals within a few hundred nanometers below the cell membrane. 
The data consists of a ``stack of frames", i.e., a sequence of 300 (210 in one experiment) images taken at a rate of 1 Hz, with each image (frame) organized in two parts where the left part contains the intensity of the fluorescence signal from syntaxin and the right side holds the granule-related signal (See Fig.~\ref{first_frame_image}ab). 
The left and right parts of each frame consist of 256$\times$256 pixels, each of size 0.16$\times$0.16~$\mu$m.
Alignment of the left and right parts was done as in \cite{gandasi14}.
The cells were unstimulated to ensure that granule disappearance reflects undocking rather than exocytosis \citep{gandasi14}. 
A total of 11 cells were included in the dataset.

\subsection{Image analysis}
Experiments involve the analysis of several cells, each of which provides a sequence (stack) 
of hundreds of TIRF images. Moreover, each image in the stack 
contains a wealth of granules and syntaxin clusters, which may convey information about underlying biological mechanism. Therefore, an automatic tool to process this imaging data is needed. Here, we outline an image processing algorithm with the aim of collecting granule trajectories and granule-specific syntaxin levels from a stack of images. Grayscale images are converted to double precision, with pixel intensity ranging from 0 (black) to 1 (white).

\begin{figure}[th]
	\centering
		\includegraphics[width=0.65\linewidth]{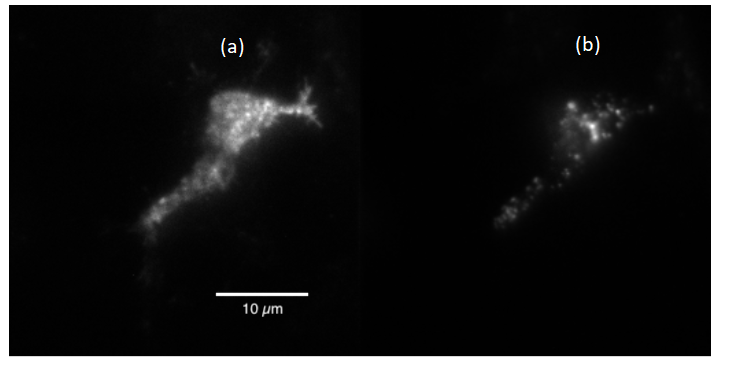}\\
	\includegraphics[width=1\linewidth]{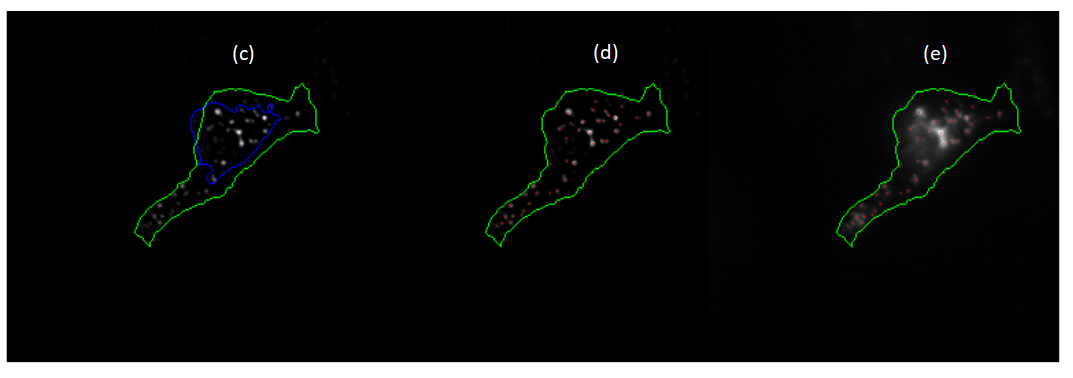}
	\caption{\textbf{Granule identification in single frames.}
    Processing of a single frame composed of a left part containing the  original syntaxin image (a) and the original granule image (b).
    Scalebar 10 $\mu$m.
(c): The cell area of interest (ROI) is defined from a combination of a ROI obtained from the syntaxin image (green) and the granule image (blue). The granule image is  processed with a bank of Laplacian of Gaussian filters (white-gray).
(d) and (e): The final ROI, defined as the union of syntaxin ROI and granule ROI, is plotted respectively on the filtered granule image  and  on the original granule image. Identified granules are marked with red points. 
	}
	\label{first_frame_image}
\end{figure}

\paragraph{Step 1: Cell area detection}
A cell area is a region of interest (ROI) which contains most of the meaningful information about the underlying biological mechanisms. 
The image obtained by averaging all images in the stack is used to detect the ROIs. 
This averaged image is binarized using the Otsu method with scaling factor $R=0.5$ or 1.0 \citep{gonzalez07}. 
Then, the binary image is filtered with morphological operations (dilation and erosion), with structural elements that take into account prior information about size and smoothness of the cells. 
Subsequently, connected areas are labeled using 8-connect criterion, which assigns the same label to adjacent non-zero pixels. 
Since a ROI should be sufficiently large and contain granules, thresholds on total number of pixels, mean and standard deviation of their intensity are applied for each connected area, to exclude too small areas and areas without granules. 
The ROIs are detected independently on syntaxin images and granule images (Figure \ref{first_frame_image}c), then the final cell area is defined as the union of the identified ROIs (Figure \ref{first_frame_image}de).

\paragraph{Step 2: Granule  detection} In order to achieve high sensitivity in the algorithm, an image with highlighted granules is first derived. 
Since the granule signal is diffraction limited (i.e., approximately Gaussian) and
granules appear in the image as white, symmetric and round objects on a dark background (Figure~\ref{first_frame_image}c), the original image is convolved with a bank of Laplacian-of-Gaussian (LoG) filters, with size $9 \times 9$, $11 \times 11$ and $13 \times 13$ pixels and standard deviation of the Gaussian distribution set to size/7, each with a positive value in the central pixel. 
In this way, 3 images are obtained, each highlighting objects of different size. 
Secondly, in order to reduce noise, a bank of average filters is applied, with the same size as the LoG filters, to the original image and the obtained images are subtracted from the corresponding LoG filtered images. For each image, negative intensity values (i.e. negative correlation between the image and the mask of the LoG filter) are set to 0. The final filtered image is obtained by taking, for each pixel, the maximum value of the 3 filtered images. 

Since residual noise is still present in the filtered image, granule detection is continued by applying a threshold $D$ to the filtered image, so as to obtain a binary image in which pixels equal to 1 indicate
the probable correspondence with 
granules. We set the threshold to $D=0.05$ or $D= 0.1$, considering the intensity of noise and granules in the filtered images. 
Candidates (pixels with intensity above the threshold)  
outside the ROI (cell area) obtained in step~1
are excluded.  
Smoothing granule images with banks of filters helps to record both small and big granules, but it may also consider blur pixels of true granules. 
Therefore, to separate overlapping granules, a square mask with size $5 \times 5$ pixels is moved across the candidate locations and local maxima are recorded. 
Consequently, 
within a square of $5 \times 5$ pixels there is only one candidate that is accepted as a true granule with its location set to be that of the local maximum. 
Identified granules are marked within the ROI contour by red spots, as shown 
respectively in the reduced-noise granule image (Figure \ref{first_frame_image}d) and in the original granule image (Figure \ref{first_frame_image}e).

\paragraph{Step 3: Creating  granule trajectories}
At the end of the granule detection step, we get a list of granule locations for each image in the stack. 
To get granule trajectories as functions of time, 
we link the same granule in subsequent images.
The detection of granule
trajectories requires setting two  
parameters of the algorithm: a maximum distance, denoted by $r$, and a maximum missing time, $M$. 
The former defines the maximum distance that a granule is allowed to move from one image to the next  
and was set to two pixels (using the max ($L^{\infty}$) metric). 
The latter, which was set to $M=5$ or $M=10$ frames, controls how the algorithm 
accepts that granules may be erroneously
non-identified (missing) in 
some of the images 
because of fluctuations in the fluorescence signal.
Allowing for such temporary missingness has the advantage of generating 
entire granule trajectories
that are less sensitive to noise in the fluorescent signal.

\begin{figure}[t]
		\includegraphics[width=1\linewidth]{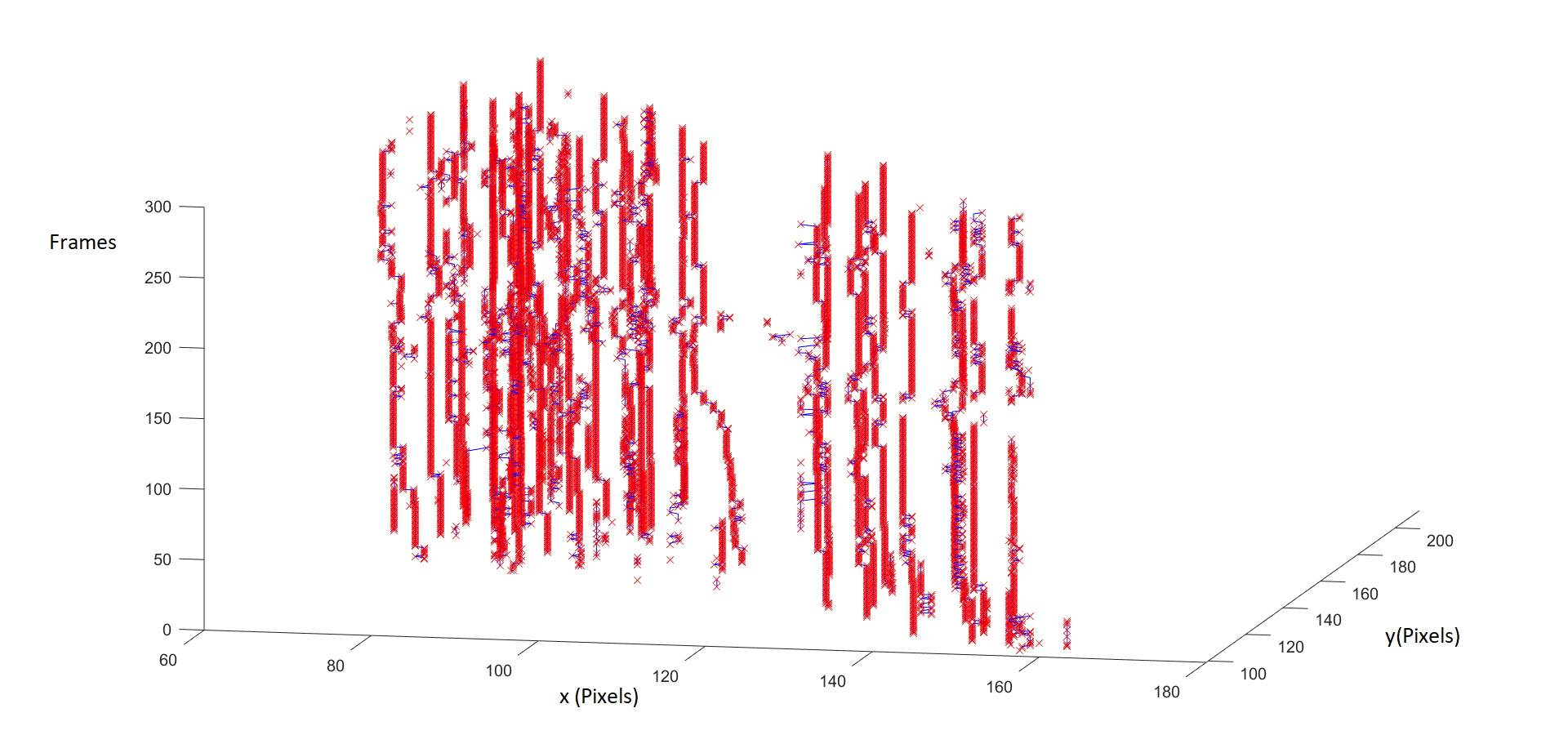}
	\caption{\textbf{Example of Identified granule trajectories.}
	    Red crosses indicate identified granules in single frames and blue lines show links between successive frames, thus forming trajectories.
    The parameters of the image analysis algorithm were $R=0.5$, $D=0.05$, $M=5$.
	}
	\label{3D_trajectotries}
\end{figure}

More concretely, granule locations of each image 
are stored 
in a binary matrix where granule centroids are denoted by $1$. 
Then, the couple of matrices related to two 
consecutive frames are 
compared and, at each granule location, an area with radius $r$ is scanned to identify granule status (i.e., the granule moved to new position, the granule disappeared, or a new granule appeared). If a granule is not found in the subsequent frame, then the algorithm continues to scan in the next frames within the accepted maximum missing time $M$. 
The procedure is continued until the last frame (Figure \ref{3D_trajectotries}).
Trajectories with length equal to a single frame were discarded from further analysis to exclude false positives resulting from the  detection procedure falsely identifying localized noise in a single frame as a granule.

\paragraph{Step 4: Computing syntaxin levels}
We follow
\citet{barg10} 
to compute syntaxin levels at each granule
by the formula $dF/S = \frac{c-a}{a-bg}$, where  
the parameters indicate  
average fluorescence in a central circle $c$, a surrounding annulus   $a$, and a background area outside the cells  $bg$. 
Since granule locations are followed frame by frame,  
the granule-specific syntaxin levels can also be recorded as functions of time. 
In other words, for a granule centered at 
$(x_t, y_t)$ in frame $t$, the corresponding syntaxin level is calculated as
\[
\frac{dF}{S}(t) = \frac{c_{x_t, y_t}(t)-a_{x_t, y_t}(t)}{a_{x_t, y_t}(t)-bg(t)}.
\]
To calculate the background of the syntaxin image $t$, $bg(t)$, we dilate the 
cell area obtained in step 1 with disk-shaped structuring element of $4$ connected element and radius of $8$,
and calculate $bg(t)$ as  
the average fluorescence intensity of the syntaxin image $t$ in the complementary region of the dilated cell area. 
On the other hand, $c_{x_t, y_t}(t)$ and $a_{x_t, y_t}(t)$ are the average fluorescence of the syntaxin image $t$ in, respectively, a kernel with size  $3\times 3$ pixels centered at the granule centroid $(x_t, y_t)$, and  in its annulus with size  $5\times 5$ pixels. Outliers, defined as $|dF/S(t)|>1$ based on inspection of histograms for the $dF/S$ values, were removed.

The following algorithm, implemented in Matlab 2021a (version 9.10.0.1739362; The MathWorks, Inc.), outlines the image processing steps.

\begin{description}
	\item[Algorithm 1] Image processing algorithm for a TIRF movie \\
	\begin{enumerate}
	    \item Read the stack of frames and separate syntaxin images $I_{syntaxin}$ from granule images $I_{granule}$
        \item Detect cell area ROI
        \item For each granule image, reduce noise and highlight granules by using banks of average filters and LoG filters, obtaining $I_{filtered}$
        \item Perform thresholding of $I_{filtered}$ to detect candidate granules, resulting in $I_{threshold}$ 
        \item Place $I_{threshold}$ on ROI to remove candidates out of ROI
        \item Separate overlapping granules by using local maxima in a defined mask
        \item Link granules over frames to get granule trajectories
        \item Dilate ROI and compute the background syntaxin $bg(t)$ for each syntaxin image
        \item Overlap syntaxin and granule images to compute $a(t)$ and $c(t)$ at each identified granule in each frame $t$
        \item Calculate the syntaxin levels $dF/S(t)$ at each identified granule in each frame $t$
        \item Remove $dF/S(t)$ outliers
    \end{enumerate}
\end{description}

\subsection{Dynamic time-to-event analysis}

\subsubsection{Aalen survival model with time-dependent covariates and time-varying coefficients}\label{sec:aalen}
The imaging data follow individual granules over time until either undocking (the event of interest) is observed or  the end of the experiment (right censoring) is reached, with simultaneous recording of granule-specific syntaxin levels. It thus has the structure that is typical of many survival studies, where subjects are monitored over time and  explanatory variables, whose values may change during the course of the study, are recorded.

We apply the flexible additive Aalen regression model \citep{aalen89} to the imaging data because of
its intuitive interpretability and
its ability to handle covariates that change over
time \citep{martinussen06,cortese10}, such as the syntaxin levels in our study. 
These are referred to as time-dependent covariates, denoted by the vector $X(t)$.
We assume that syntaxin levels 
are external (exogenous) time-dependent covariates.
Such covariates are 
longitudinal processes that change value over time, but 
whose future path is not influenced
by the observation of the event of interest --
the covariate process is external to (and exists independently of) the event process. 
Applying this assumption to our context, 
the local syntaxin level is supposed
not to change because of undocking on the relevant time scale, motivated by the fact the syntaxin molecules are present in the cell membrane independently of the presence of a granule. Under this assumption,
survival curves for prescribed covariate paths can be interpreted as survival probabilities, whereas for internal (endogenous) covariates they are model-implied curves only 
\citep{cortese10, kalbfleisch02}.
Moreover, since the effects of the covariates on the event rate
(here, undocking rate) may change over time, we include time-varying effects denoted by $\beta(t)$.
The hazard function related to the undocking rate is then modeled nonparametrically as
\begin{equation}
\lambda\{t|X(t)\} = \lambda_0(t) + \beta(t)^T X(t) .
\label{hazard_tpd_cov}
\end{equation}
The baseline hazard function $\lambda_0(t)$ and the regression coefficients 
$\beta(t)$ can be estimated nonparametrically, and statistical tests for the null hypotheses of $\beta_j(t)=0$, i.e., no effect of the single covariate $X_j(t)$, and $\beta_j(t) = \beta_j$, i.e., time-constant effect of $X_j(t)$, can be performed.
In practice, estimates of the cumulative baseline hazard, $\Lambda_0(t)=\int_0^t\lambda_0(s)ds$, 
and cumulative effects, $B(t)=\int_0^t\beta(s)ds$, are obtained.
Moreover, it is possible to estimate the survival function  $S(t|X) = \exp\left(-\Lambda\{t|X\}\right)$, where $\Lambda\{t|X\}=\int_0^t\lambda\{s|X(s)\}ds$ is the cumulative hazard function.

When the effect $\beta_j(t)$ of covariate $X_j(t)$ is time dependent, one approach to allow parametric quantification of the effect
is to assume that $\beta_j(t)$ is piecewise constant changing at predefined cut points, e.g., 
\begin{equation}\label{piecewise}
\beta_j(t) = \beta_{1,j} I(t \leq t_1) + \beta_{2,j} I(t_1< t \leq t_2)+ \beta_{3,j} I( t_2<t),
\end{equation}
where the effect is allowed to change only at the cut points $t_1$ and $t_2$.
This simplification leads to a semi-parametric version of the additive Aalen regression model.

\subsubsection{Regression modeling of the granule undocking rate}
To study  the granule undocking rate, 
we fitted an Aalen model with time-dependent covariates and time-varying coefficients to the  
data extracted by the image analysis algorithm described above. 
The model considered a time-constant binary covariate ($newc$)
that describes if a granule  appeared at the plasma membrane during the experiment \mbox{(``newcomer", $newc=1$)} or if the granule was present from the beginning of the experiment (``predocked", $newc=0$). 
For the predocked granules, time was running from the beginning of the experiment ($t=0$), whereas for newcomers, time was shifted so that $t=0$ corresponds to the arrival of the granule at the membrane, i.e., the timescale of newcomer granules is aligned to their appearance.
In addition, we included syntaxin levels, measured as $dF/S(t)$ at the individual granules, as a time-dependent covariate ($syn(t)$). 
In order to reduce noise in the data, $syn(t)$ was calculated as the average of $dF/S(t)$ over each 10-second interval from the appearance of the granule at the cell membrane (in case of a newcomer), or from the beginning of the experiment (for predocked granules),
until the end of the experiment or until undocking. 
An interaction term between $newc$ and $syn(t)$ was also included in the model to study 
possible differences in the effect of syntaxin between newcomer and predocked granules.
The maximum considered time was set to 200 seconds  due to a low number of events after this time, leading to unreliable estimates.

The effects of the newcomer indicator, of syntaxin level, and of the interaction term were all assumed to be time-varying, and  denoted by the regression coefficients 
$\beta_{n}(t)$, $\beta_{s}(t)$ and $\beta_{s:n}(t)$, respectively. 
The final Aalen model for the undocking rate is then
\begin{equation}\label{form1}
\lambda(t) = \lambda_0(t) + \beta_n(t)\cdot  newc +\beta_s(t) \cdot syn(t)+  \beta_{s:n}(t)\cdot  syn(t)\cdot newc \ .
\end{equation}

The model was reparametrized to give explicit estimates of the effect of syntaxin in predocked and newcomer granules separately, as
\begin{equation}\label{form2}
\lambda(t) = \lambda_0(t) + \beta_n(t)\cdot  newc + \beta^P_s(t) \cdot syn(t)\cdot predocked +\beta^N_s(t)\cdot  syn(t)\cdot newc,
\end{equation}
where the indicator $predocked = 1-newc$ indicates predocked granules. The relation between the two formulations is $\beta^P_s(t)=\beta_s(t)$ (the syntaxin effect for predocked granules) and $\beta^N_s(t) =\beta_s(t)+\beta_{s:n}(t)$ (the effect for newcomers). 
We combined this reformulation \eqref{form2} with  piecewise-constant regression coefficients for $\beta^P_s(t)$ and $\beta^N_s(t)$, similar to
\eqref{piecewise}.
Cut points were identified  by looking for
changes in the slope of 
the estimated cumulative functions  
$\hat B_s(t)$ and $\hat B_{s:n}(t)$, 
since such changes indicate effect trends.
We found that a reasonable cut point 
was $t_1=60$ sec, 
and hence defined the piecewise-constant coefficients as
\begin{equation*}\label{piecewise2}
\beta_s^P(t) = \beta_{1}^P I(t \leq 60) + \beta_{2}^P I(t>60),\quad
\beta_s^N(t) = \beta_{1}^N I(t \leq 60) + \beta_{2}^N I(t>60).
\end{equation*}
Thus,
$\beta^P_1$ and $\beta^N_1$ quantify, respectively, the effects of syntaxin in the predocked and newcomer granule populations on the undocking rate during the first minute, whereas $\beta^P_2$ and $\beta^N_2$ represent the effects 
from 60 to 200 seconds. 

In all analyses, 
robust standard errors were calculated by accounting for the grouped structure of the data, treating cells as groups.

\section{Results}
We processed live cell imaging data from 11 INS-1 cells to obtain survival times for individual insulin granules and corresponding time-dependent local syntaxin levels as explained in Section~\ref{methods}. With the image analysis parameters $R=0.5$, $D=0.05$ and $M=5$, we identified 836 granules that were present at the beginning of the experiments (\emph{predocked granules}) and 3022 granules that appeared during the experiments (\emph{newcomer granules}).
Of these, 502 (60\%) predocked and 2589 (85\%) newcomer granules were observed to undock -- our event of interest -- while the remaining ones were censored due to the end of the experiment.
The data were analyzed by adapting dynamic survival models to the TIRF microscopy context observing insulin exocytosis and local syntaxin levels, 
in particular with additive Aalen models considering time-varying effects and time-dependent covariates.

\subsection{Newcomer granules accumulate syntaxin}
\label{sec:syntaxin}
\begin{figure}[tb]
	\centering
	\includegraphics[width=0.85\textwidth]
    {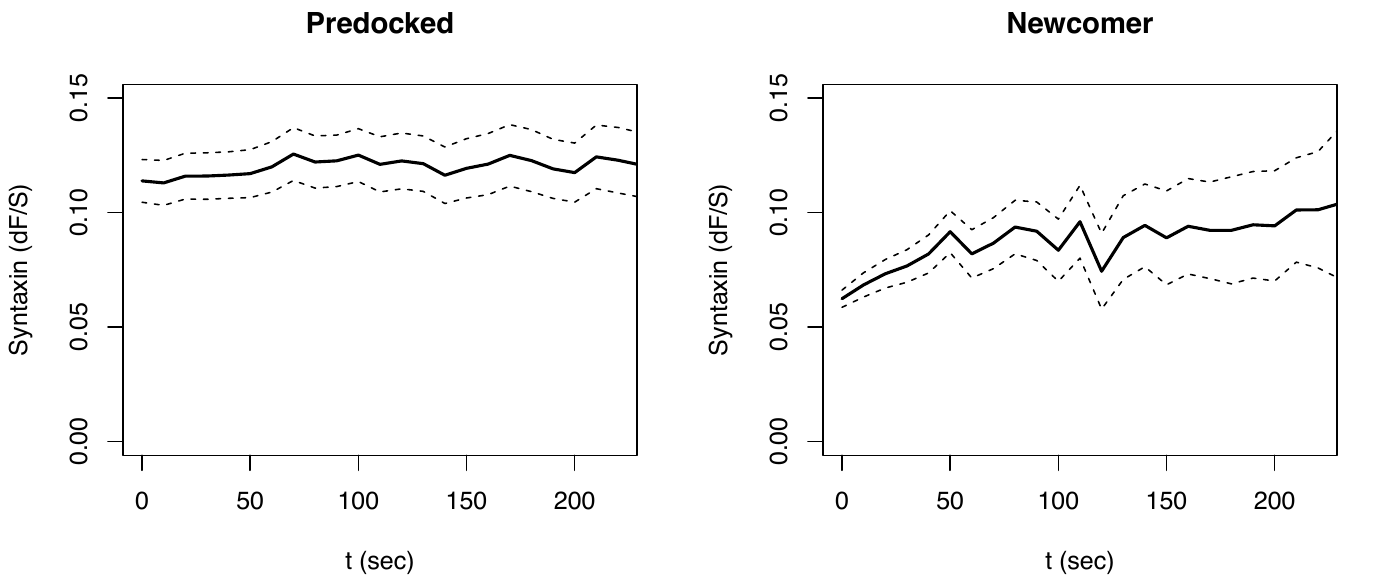}
	\caption{Dynamics of syntaxin levels $syn(t)$ (sample means over 10 seconds intervals $\pm$ pointwise 95\% confidence intervals) in the groups of predocked and newcomer granules (respectively 836 and 3022 granules in 11 cells). 
    Time runs from the beginning of the experiment for predocked granules, and from the arrival at the cell membrane for newcomer granules. 
    The parameters of the image analysis algorithm were $R=0.5$, $D=0.05$, $M=5$.
	}
	\label{syntaxin_level}
\end{figure}

Average syntaxin levels tended to be higher  in predocked granules  compared to newly arrived (newcomer) granules, but with substantial granule-to-granule and temporal variation (Fig.~\ref{syntaxin_level}).
Interestingly, while the average syntaxin levels were nearly constant in predocked granules ($dF/S\approx 0.12$), newcomer granules accumulated syntaxin during the experiment: $dF/S$ increased from $\sim$0.07 to $\sim$0.10 during the first minute after arrival, and the levels in the two groups were not significantly different for times larger than 150 sec. 
To exclude selection bias as the reason for the early increase (which could be caused by earlier undocking of granules with less syntaxin), we verified that the same pattern was seen in newcomer granules that stayed at the membrane for at least 60 seconds (not shown).
Thus, syntaxin levels are time dependent, which must be taken into consideration in the statistical model.

\subsection{Syntaxin levels and predocking 
  dynamically affect the undocking rate} 
The flexible Aalen model with time-dependent syntaxin levels and the newcomer indicator as covariates was applied to estimate the undocking rate.
We used the \texttt{aalen} function in the  R package {\tt timereg} \citep{martinussen06,scheike11} to obtain nonparametric estimates of the cumulative time-varying regression coefficients and
to test assumptions of time-constant coefficients.
The maximum considered time was set to 200 seconds  due to a low number of events after this time, leading to unreliable estimates.
Table \ref{tab: test time-dependent} shows results about the hypothesis tests for non-significant effects and time-invariant effects. 
We find that all variables, i.e., 
baseline hazard, local syntaxin level, 
the newcomer indicator, and the syntaxin-newcomer interaction term, influence the undocking rates significantly, as indicated by the $p$-values related to the Supremum test. 
Moreover, both Kolmogorov-Smirnov and Cramer von Mises tests confirmed that 
all variables except syntaxin levels (although borderline, $p=0.07$)  
have time-varying effects on the undocking rates. 
The fact that the syntaxin-newcomer interaction term is significant and has a time-varying effect indicates that syntaxin affects the undocking rate differently in newcomers compared to predocked granules, and that this difference changes over time.

\begin{table}[b] 
\centering 
	\caption{Test for nonparametric terms using time-dependent covariates and time-varying coefficients in Aalen model} 
	\label{tab: test time-dependent} 
    {\footnotesize
		\begin{tabular}{@{}l cc  cc  cc@{}} 
			\\[-1.8ex]\hline 
			\hline \\[-1.8ex] 
			&\multicolumn{2}{c}{\textit{Supremum test for}} &  \multicolumn{4}{c}{\textit{Tests for time invariant effects:}} \\ 			&  \multicolumn{2}{c}{\textit{non-significant effects}}  & \multicolumn{2}{c}{\textit{Kolmogorov-Smirnov}} &  \multicolumn{2}{c}{\textit{Cramer-von Mises}}\\ 
			\hline \\[-1.8ex] 
			& Test value & $p$-value &   Test value & $p$-value & Test value & $p$-value \\
			\hline \\[-1.8ex] 
			{Intercept}&6.16 & 0.000 &           0.110 &0.001 &  1.03 &0.000 \\
			{Newcomer}&29.90 & 0.000 &          0.812 &0.000 &  69.00 &0.000 \\
			{Syntaxin}&3.10 & 0.017 &            0.275 &0.076 &  5.01 &0.071 \\
			{Syntaxin:Newcomer}&4.06 & 0.000 &   1.130 &0.006 &  88.90 &0.002 \\
			\hline\hline

	\end{tabular} 
    }
\end{table}

\begin{figure}[t]
	\centering
	\includegraphics[width=\textwidth]{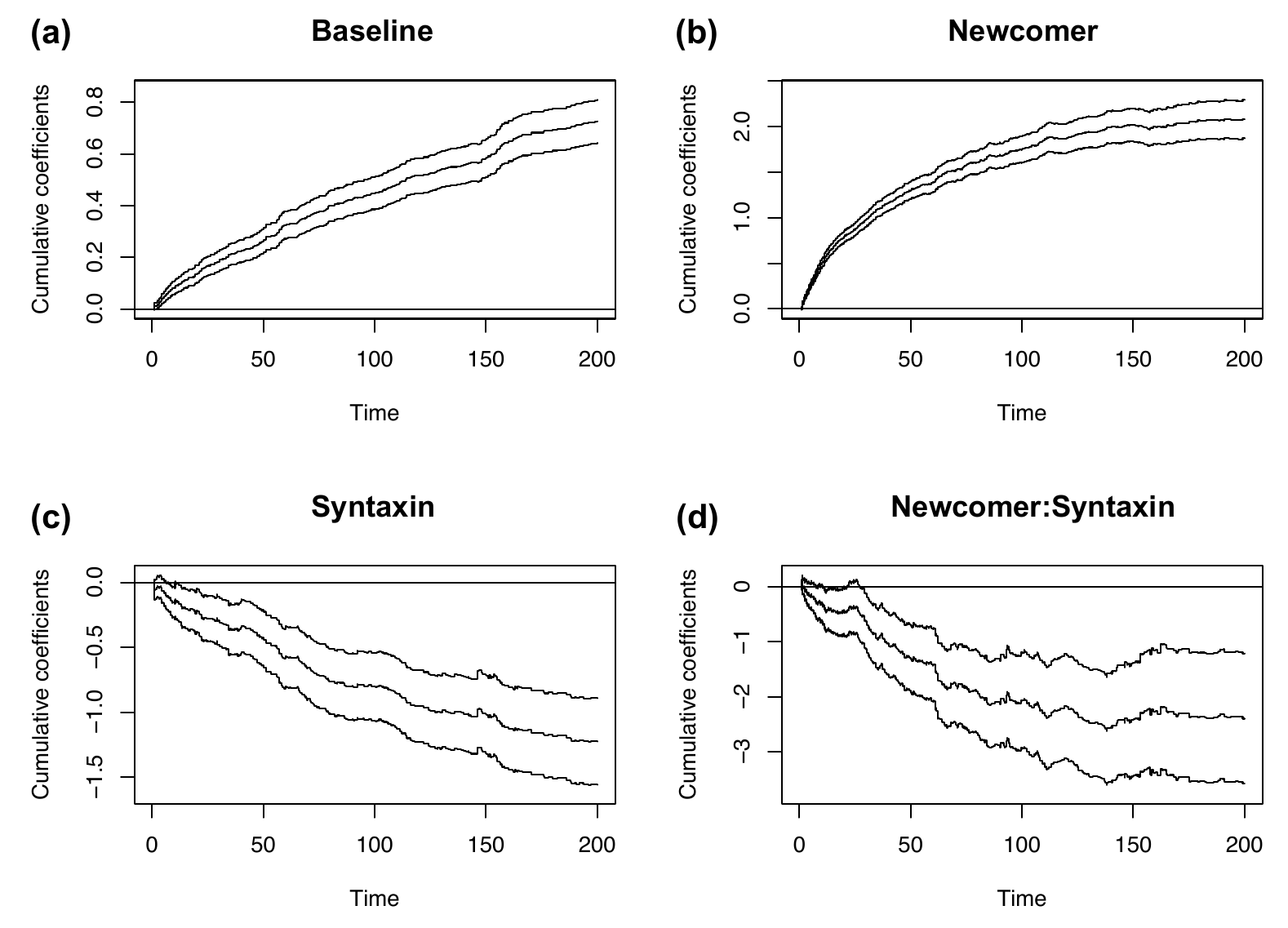}
	\caption{Model results using formulation \eqref{form1}.
	(a) Estimated cumulative baseline hazard $\hat\Lambda_0(t)$.
	  Cumulative regression coefficients for (b) the newcomer indicator, 
     (c) syntaxin      and (d) their interaction.  
	Parameters of the image analysis algorithm as in Fig.~\ref{syntaxin_level}.
    }
	\label{syntaxin_effect}
\end{figure}

The estimated cumulative baseline hazard $\hat \Lambda_0(t)$ increases slowly with a nearly constant slope (Fig.~\ref{syntaxin_effect}a). This curve indicates that, in the absence of granule-associated syntaxin, the undocking rate of predocked granules is positive and nearly constant. The initial slightly higher rate of undocking, indicated by the steeper slope in the first few seconds, is likely due to the presence of granules that were present at the beginning of the experiment but had arrived at the membrane shortly before the first frame, and therefore had a higher undocking rate. In other words, although they were classified as predocked granules, since they were present in the first frame, in reality they were more similar to granules classified as newcomers. 

On the contrary, the estimated cumulative effect  $\hat B_n(t)$ of the newcomer indicator, which models the additional cumulative rate of undocking in the newcomer granules compared to the predocked ones, initially increases quickly and then levels off and becomes nearly horizontal for $t>120$ sec (Fig.~\ref{syntaxin_effect}b). 
This indicates that newcomer granules have a much higher undocking rate than the predocked granules during the first 10-20 seconds after their appearance at the cell membrane. 
Their undocking rate then gradually decreases and becomes similar to the predocked granules after $\sim$2 minutes. Thus, neglecting the contribution of syntaxin, this result suggests that it takes about two minutes for granules to dock.

The estimated cumulative effect  $\hat B_s(t)$ of $syn(t)$, the time-dependent syntaxin level, shows consistent negative slope, indicating that syntaxin lowers the rate of undocking, i.e., it has a stabilizing 
effect with no significant time variation, for the predocked granules (Fig.~\ref{syntaxin_effect}c). 
The estimated cumulative effect $\hat B_{s:n}(t)$ of the interaction term $syn(t)\cdot newc$, which quantifies any additional effect of syntaxin in the newcomer granules compared to the predocked ones,  has negative slope for the first 
$\sim$60-90 seconds, meaning that syntaxin had a stronger stabilizing effect in the newcomers, compared to the predocked granules, during the first  to (less than) two minutes after their arrival at the cell membrane (Fig.~\ref{syntaxin_effect}d). 
After then, there was no difference in the estimated effect of syntaxin between the two types of granules, as seen by the nearly horizontal cumulative effect $\hat B_{s:n}(t)$.

\begin{figure}[t]
	\centering
	\includegraphics[width=0.82\textwidth]{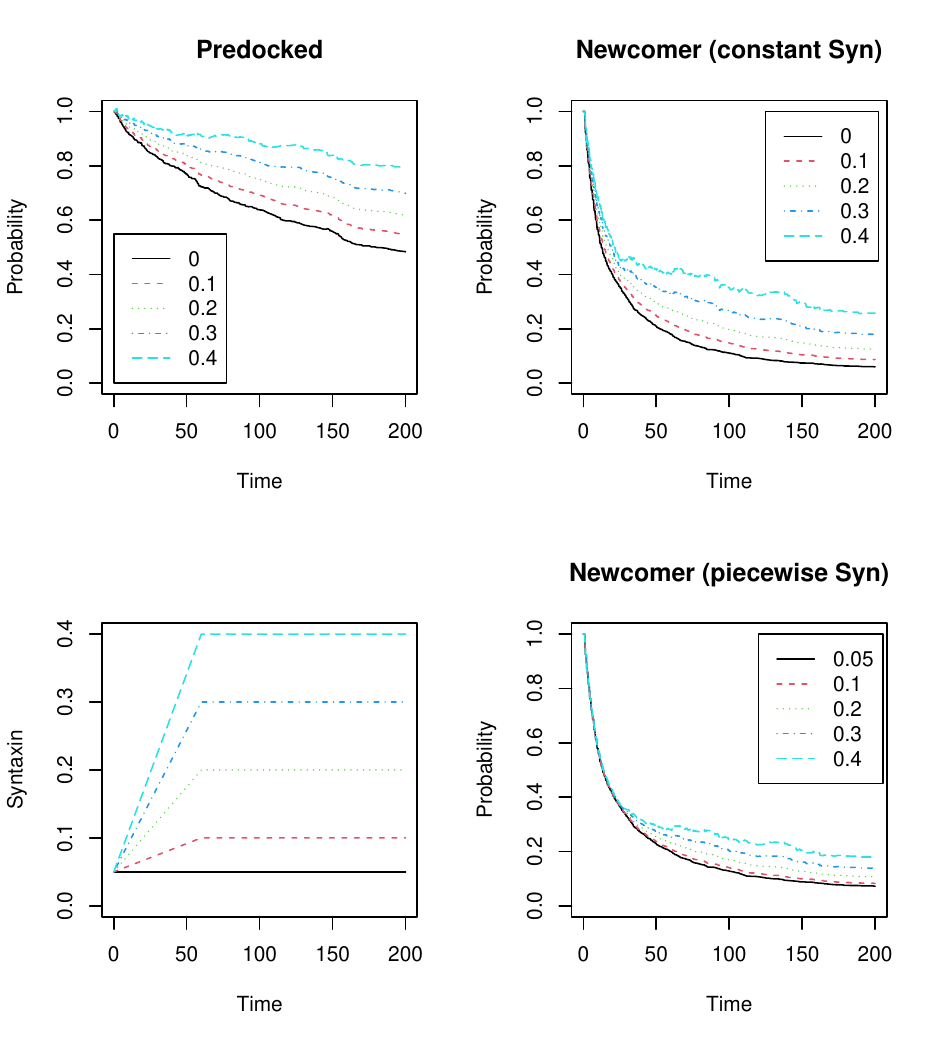}
	\caption{Predicted survival curves 
    at different levels 
    and paths of syntaxin. 
    \textit{Upper panels}: Model-based survival predictions for predocked (\emph{left}) and newcomer (\emph{right}) granules at constant syntaxin levels.
    \textit{Lower panels}: Model-based survival predictions for newcomer granules (\emph{right}) with syntaxin (\emph{left}) increasing from 0.05 to different levels during the first 60 seconds, after which the level is assumed constant.
    Parameters of the image analysis algorithm as in Fig.~\ref{syntaxin_level}.}
	\label{survival_curves}
\end{figure}

Under the exogeneity assumption (Section~\ref{sec:aalen}), Fig.~\ref{survival_curves} shows predicted survival curves $\hat S(t)$ for hypothesized, prescribed  
syntaxin values and patterns. These curves indicate the predicted probability of a granule remaining at the membrane for at least a given time since its arrival (for newcomers) or since the beginning of the experiment (for predocked granules).
In the predocked group, 
we assumed constant syntaxin levels (see Fig.~\ref{syntaxin_level}) and found that the predicted
survival curves  decrease gradually, and reach values around 0.5 at time $t=200$ seconds at baseline syntaxin ($syn=0$), approximately 0.6 with moderately high levels of granule-associated syntaxin ($syn=0.2$), and almost 0.8 in the case of very high syntaxin levels ($syn=0.4$, corresponding to the $\sim$0.975 percentile). 
Thus, we predict that 1 out of 2 predocked granules without syntaxin-enrichment will undock in 200 seconds, but only 1 out of 5 predocked granules with very high level of syntaxin will do so. 

For newcomer granules and at constant syntaxin levels, the predicted 
survival probability drops rapidly, and the predicted probability of newcomer granules remaining at the membrane for more than 60 seconds is $\sim$0.18 for $syn=0$, but $\sim$50\% higher ($\sim$0.27) with $syn=0.2$, and more than twice as high ($\sim$0.4) for very high levels of granule-associated syntaxin ($syn=0.4$).
At $t=200$ seconds, the survival curve  for $syn=0$ has reached $\sim 0.06$, which is doubled to approximately $ 0.12$  in the case of $syn=0.2$, and becomes more than 0.25 for high local syntaxin levels ($syn=0.4$). 

To investigate the effect of syntaxin accumulation after arrival at the membrane (Fig.~\ref{syntaxin_level}), we inserted time-dependent, piecewise-linear syntaxin patterns into the estimated model to obtain predicted survival curves for newcomer granules. 
Syntaxin was assumed either to be constant and equal to 0.05 or 
to increase linearly from a level of 0.05 to either 0.1, 0.2, 0.3, or 0.4 during the first 60 seconds. 
The predicted survival curves were virtually overlapping during the first 30 seconds and reached $\sim$0.35 at this time. 
The curves then departed, decreasing less rapidly for higher levels of syntaxin,  and after 200 seconds the predicted probabilities were $\sim$0.07 at a final syntaxin level of $syn=0.05$, $\sim$0.11 at $syn=0.2$, and $\sim$0.18 at $syn=0.4$. 
The final survival probabilities are slightly lower than the corresponding numbers obtained for constant syntaxin levels for $syn=0.1$ and $syn=0.2$, but almost 30\% lower (0.18 vs.~0.25) for $syn=0.4$.

Thus, 
accumulation of syntaxin at the granule after arrival at the membrane increases the probability of successful docking 
little for the observed average path shown in Fig.~\ref{syntaxin_level} but substantially in the case of large accumulation.
Moreover, the amount of syntaxin already present at the arrival location is also important to avoid early undocking.

\subsection{Quantifying the effects of syntaxin levels with the semiparametric Aalen additive model} 

To quantify how the effect of syntaxin varied over time, we 
assumed that
the regression coefficients related to syntaxin are piecewise-constant step functions. 
Based on Figure \ref{syntaxin_effect},  decided to use  
a cut point at $t=60$ seconds.
To get immediately interpretable results for the predocked and newcomer granules, we used the reparametrization of the model given in \eqref{form2}.
The function {\tt aalen} was used to get parametric estimates of the  
regression coefficients.

Table \ref{tab: step_function_res} reports the results, which are in line with the conclusions based on the nonparametric analysis above. 
In the predocked granules, the effect of syntaxin is nearly constant and negative, with a tendency to  decrease in strength over time. 
We 
estimate that the regression coefficient changes  
from $-0.0095\pm 0.0037$ (for $t\leq 60$ seconds)
to $-0.0049\pm 0.0020$ (for $t>60$ seconds), however, the difference is not statistically significant.  
This result means that for an increase in syntaxin levels of $dF/S=0.1$ (see average syntaxin levels in Fig.~\ref{syntaxin_level}), the undocking rate is lowered by approximately  
$0.00095$/sec in the first time-interval and $\sim$0.00049/s in the second interval. 
These values should be compared to the baseline hazard, which from Fig.~\ref{syntaxin_effect} can be calculated to be approximately $ 0.7/(200\text{ sec}) = 0.0035$/sec. 
Similarly, predocked granules with high but physiological levels of syntaxin (e.g.~$dF/S=0.15$) have a 15-31\% lower undocking rate compared to predocked granules with low syntaxin levels ($dF/S=0.05)$.

The effect of syntaxin was 3-4 times stronger in newcomers compared to predocked granules (for example, for $t\leq 60$ sec, $\hat\beta_1^N/\hat\beta_1^P =  (-0.0339)/(-0.0095)\approx 3.6$).
For comparison (see Fig.~\ref{syntaxin_effect}), in the absence of granule-associated syntaxin and during the first 30 seconds after arrival at the membrane, the undocking rate of a newcomer granule is approximately $(0.2+0.9)/(30\text{ sec}) \approx 0.037$/sec, whereas with a syntaxin level of $dF/S=0.1$ this rate is reduced by 0.0034/sec ($\sim$10\%). 
This finding highlights that syntaxin is particularly important for  
docking shortly after arrival at the cell membrane when the undocking rate is very high, in order to keep the granule at the membrane and allow more syntaxin and other docking molecules to arrive and stabilize the docked state.

\begin{table}[tbp] \centering 
	\caption{\it Estimated model parameters using  piecewise-constant syntaxin effects. Parameters of the image analysis algorithm as in Fig.~\ref{syntaxin_level}.} 
	\label{tab: step_function_res} 
	\begin{tabular}{@{\extracolsep{2pt}}l c c c c c } 
		\\[-1.8ex]\hline 
		\hline \\[-1.8ex] 
		Parameter                 & Estimates & & Robust SE & & $p$-value\\	\hline \\[-1.8ex]
				
        $\beta_1^P$ (syn:predocked, $t\leq 60$ sec) & $-0.0095$ & & 0.0037 & & $0.011$\\
		$\beta_2^P$ (syn:predocked, $t>60$ sec)  & $-0.0049$ & & 0.0020 & & $0.015$\\
		 \\[-1.8ex]
		$\beta_1^N$ (syn:newcomer, $t\leq 60$ sec) & $-0.0339$ & & 0.0101 & &$0.001$\\
		$\beta_2^N$ (syn:newcomer, $t>60$ sec) &$ -0.0179$& & 0.0041 & & $0.000$\\
		
		\hline\hline

	\end{tabular} 
\end{table}

\subsection{Different parameter settings in the image analysis do not affect the biological conclusions}
To understand if different settings of the image analysis algorithm influence the statistical conclusions,  
we repeated the analysis with Aalen models for several 
datasets generated by eight combinations of the different parameters used when extracting the data (see Methods): granule detection threshold ($D = 0.05,\, D = 0.1$), ROI-defining parameter ($R = 0.5,\, R = 1$), and the maximum number of ``missing frames" in granule trajectories ($M=5, \,  M=10$). 
Increasing $D$ to 0.1 results in $\sim$30\% fewer granules being detected,
setting $R$ to 1 results in smaller ROIs and consequently the number of detected granules drops by 15--20\%  with no change in individual trajectory lengths, whereas
increasing $M$ from 5 to 10 results in longer trajectories and a reduction in the number of granules.
Based on visual inspection of the non-parametric estimates (similar to Fig.~\ref{syntaxin_effect}), 
we decided to use 
a single cut point at $t=60$ seconds
for all investigated datasets.

The estimated effects of syntaxin on the undocking rate, for predocked and newcomer granules and for the two
time intervals,
were similar for all the datasets obtained using different parameters in the image analysis algorithm
(Table~\ref{Comparison table}).
Notably, during the first interval (0,60] seconds, we  
found that syntaxin had a strong and highly significant stabilizing effect for newcomer granules with regression coefficient that was systematically estimated to be approximately $-0.033$. 
During the second interval,
although the estimated regression coefficient varied between 
approximately $-0.008$ and $-0.018$, the effect was consistently found to be reduced compared to the first time interval, and statistically significant in all cases at 5\% level, except one only significant at 10\% level.
For the predocked granules, the coefficients were found consistently to be negative, falling in the interval $[-0.0095, -0.0061]$, nearly time-constant and (borderline) significant during the first 
minute for all the datasets except one.
After 60 seconds, the coefficients were found to be lower in size and between $[-0.0053, -0.0029]$ and 
non-significant in the cases where the granule-detection threshold was set to $D=0.1$.
Notably, these are the settings with fewer events, since a granule must show a clearer fluorescence signal to be detected due to the higher detection threshold, which may be reason for the higher $p$ values.

We conclude, independently of the settings used for the image analysis algorithm used to extract the datasets, that syntaxin lowers the undocking rate of predocked granules 
and in a nearly time-constant manner. 
For newcomers, syntaxin has a strong stabilizing effect during the first minute after arrival at the membrane, after which the influence of syntaxin on undocking gradually weakens.

\begin{landscape}

\begin{table}[tbp] \centering 
	\caption{Comparison of estimated coefficients (Robust SE) of Aalen models applied to datasets obtained with different settings during the image analysis. 
    Image analysis parameters are used for detecting granules (threshold $D$), defining ROI (Otsu scaling factor $R$), and constructing granule trajectories (maximum missing time $M$).
    The first column with settings $D=0.05$, $R=0.5$, $M=5$ corresponds to the results in Table~\ref{tab: step_function_res}.\\ \ 
	} 
	\label{Comparison table} 
	{
    \small
		\begin{tabular}{@{\extracolsep{-2pt}}c|c|c|c|c|c|c|c|c} 
            \hline 
			\hline \\[-1.8ex] 
			& \multicolumn{8}{c}{\textbf{Image analysis parameters}} \\ 
            & \multicolumn{4}{c|}{$D=0.05$} & \multicolumn{4}{c}{$D=0.1$}\\
            & \multicolumn{2}{c|}{$R=0.5$} & \multicolumn{2}{c|}{$R=1$} & \multicolumn{2}{c|}{$R=0.5$} & \multicolumn{2}{c}{$R=1$}\\
            & $M=5$ & $M=10$ & $M=5$ & $M=10$ & $M=5$ & $M=10$ & $M=5$ & $M=10$ \\ 
			\hline             \hline \\[-1.8ex] 
$\beta_1^P$ & $-0.0095^{*} $ & $ -0.0067^{+} $ & $ -0.0066^{+} $ & $ -0.0061^{+} $ & $ -0.0075 $ & $ -0.0064^{+} $ & $ -0.0094^{*} $ & $ -0.0078^{*} $ \\
& $(0.0037) $   & $(0.0035) $   & $(0.0038) $   & $(0.0032) $   & $(0.0048) $   & $(0.0036) $   & $(0.0045) $   & $(0.0037) $ \\ 
$\beta_2^P$ & $-0.0049^{*} $ & $ -0.0048^{*} $ & $ -0.0051^{*} $ & $ -0.0053^{*} $ & $ -0.0030 $ & $ -0.0029 $ & $ -0.0034 $ & $ -0.0031 $ \\
& $(0.0020) $   & $(0.0021) $   & $(0.0023) $   & $(0.0024) $   & $(0.0024) $   & $(0.0025) $   & $(0.0027) $   & $(0.0028) $ \\ 
            \\ \\[-3ex] 
$\beta_1^N$ & $-0.0339^{***} $ & $ -0.0324^{**} $ & $ -0.0337^{***} $ & $ -0.0345^{***} $ & $ -0.0301^{***} $ & $ -0.0324^{**} $ & $ -0.0318^{***} $ & $ -0.0322^{***} $ \\ 
& $(0.0101) $  & $(0.0122) $  & $(0.0063) $  & $(0.0072) $  & $(0.0084) $  & $(0.011) $  & $(0.0082) $  & $(0.0087) $ \\
$\beta_2^N$ & $-0.0179^{***} $ & $ -0.0132^{**} $ & $ -0.0098^{*} $ & $ -0.0095^{*} $ & $ -0.0106^{*} $ & $ -0.0079^{+} $ & $ -0.0094^{**} $ & $ -0.0106^{*} $ \\
& $(0.0041) $  & $(0.0044) $  & $(0.0045) $  & $(0.0042) $  & $(0.0042) $  & $(0.0046) $  & $(0.0031) $  & $(0.0043) $ \\ 
			& & & & & & & & \\[-1ex] 
			\hline \\[-1.8ex] 
			No. granules & 3858 & 3221 & 3104 & 2581 & 2660 & 2249 & 2263 & 1921	\\ 
			 \\[-1.8ex] \hline 
			\hline \multicolumn{9}{r}{ }\\[-1.8ex] 
            \multicolumn{9}{r}{$^+$ p$<0.1$; $^{*}$p$<$0.05; $^{**}$p$<$0.01; $^{***}$p$<$0.001} \\ 
		\end{tabular} 
	}
\end{table}

\end{landscape}

\section{Discussion and Conclusions}
Novel applications of modern survival analysis approaches can provide statistically valid answers to research questions in areas of research where these techniques traditionally have not been applied, such as cell biology. 
Here, we showed how flexible survival models that take into account a time-dependent covariate such as the complex
syntaxin process at the single insulin granules, can estimate and quantify how syntaxin influences the rate of undocking time-varyingly. 
Moreover, the method allowed us to extract important differences between predocked and newcomer granules.

Local syntaxin level at the single granule entered the model as an exogeneous time-dependent covariate. This choice reflects the observation that newcomer granules accumulate syntaxin during the first $\sim$60 seconds after arrival at the membrane (see Section \ref{sec:syntaxin} and Fig.~\ref{syntaxin_level}).
Exogeneity corresponds to 
the local syntaxin level being assumed not to change because of undocking on the time scale considered. 
Syntaxin is present in the cell membrane independently of the granule, and  our covariate measures local syntaxin levels at the granule, that is, the syntaxin that -- e.g., due to spatial movements -- may have accumulated at the granule.
Including  spatial considerations would make an interesting future study.
Note that the hazard estimates are valid even if the exogeneity assumption is violated, as are the predicted model-based survival curves (Fig.~\ref{survival_curves}) when interpreted as model-implied for the prescribed covariate paths.

We found that syntaxin greatly reduces the undocking rate and, consequently, increases the survival time. Our model predictions (Fig.~\ref{survival_curves}) show that 
in the absence of
granule-associated syntaxin ($dF/S=0$) 20\% of newcomer granules are expected not to undock before $\sim50$ seconds. 
For a constant local syntaxin level of $dF/S=0.1$,  
the same predicted survival probability of 20\% is observed $\sim$70 seconds, and for higher constant syntaxin levels ($dF/S=0.2$) 20\% of the granules are predicted to remain at the membrane for more than $\sim$95 seconds.
This latter prediction assumes that the syntaxin level is 0.2 already as the granule arrives at the membrane. 
In contrast, for a time-dependent path assuming that the syntaxin level is only 0.05 at arrival and then increases linearly to $dF/S=0.2$ during 60 seconds after which it is constant, the predicted survival probability reaches 0.2 already at $\sim$77 seconds, rather than $\sim$95 seconds.
This comparison between the time-constant and time-dependent syntaxin paths illustrates that the amount of syntaxin at the arrival site is important for avoiding early undocking.

Interestingly, for newcomer granules, the effect of syntaxin was 
time-varying, being very strong shortly after arrival at the membrane and gradually declining after the first  minute, when it then became comparable to the syntaxin effect in predocked granules. 
Moreover, the baseline undocking rate for newcomers approached the one for predocked granules after $\sim$120 seconds (Fig.~\ref{syntaxin_effect}). 
Together this suggests that it takes approximately 2 minutes for granules to dock, with syntaxin being very important just after arrival to the membrane for keeping the granules in a tethered state, thus prolonging the survival time enough to allow other docking proteins, such as RIM2 \cite{yasuda10},  to engage, which eventually lowers the effect of syntaxin as these other proteins may plausibly substitute partially for syntaxin.

Our analysis has some limitations. First, the data come from 11 unstimulated INS-1 cells. The robust standard errors are based on the cells being the clusters and therefore rest on a small number of clusters. Further, generalization to other cell types, such as human beta-cells and neurons, remains to be shown. 
Second, the exogeneity of the syntaxin signal could not be verified with our data, since granules and syntaxin levels were not followed after undocking.
Third, the cut point at 60 s was chosen by visual inspection of the nonparametric estimates; future modeling may directly estimate the optimal cutpoint based on data analysis.

In order to obtain statistically sound results it is necessary to work with a sufficiently rich dataset. We therefore devised an image-analysis algorithm to automatically extract granule data from the experimentally recorded TIRFM videos. The algorithm automatically identifies granules in single frames and then links this information across frames to obtain single-granule trajectories. 
Compared to a recently published method \citep{makam24}, which is also based on recognizing granules in single frames, our method is completely automatic once the parameters of the algorithm have been set, with no need for human intervention for identifying the moment of granule undocking, i.e., our event of interest. Moreover, we automatically generate granule trajectories and extract the local, time-dependent syntaxin levels, thus preparing a dataset that can readily be analyzed with the proposed flexible time-to-event statistical model.

Importantly, we find that  the statistical results are relatively insensitive to the settings of the image analysis algorithm within reasonable variations. 
This finding 
supports
that the biological conclusions are robust to the main point of human intervention in the data preparation pipeline, 
so
that the scientific insight does not hinge on the 
choices made during the data preprocessing step.  
Moreover, it suggests that minor changes in the experimental conditions
do not influence the biological findings.

In summary, we have suggested a pipeline for data analysis of state-of-the-art biological data at the subcellular level that combines image analysis and flexible survival analysis applied in a novel context. 
Our approach should be applicable for similar datasets from other cell types, e.g. neurons, and illustrates how advanced biostatistical methodology typically applied in clinical settings can be adapted to investigate scientific questions in other areas of biology and physiology.

\section*{Acknowledgements}
The authors 
acknowledge contributions from Elisa Candeo at the University of Padova during the early phases of the work. 

\section*{Funding}
The research of GC was funded by grant PRIN 2017 (20178S4EK9) from the Italian Ministry of University and Research.
NRG was funded via NovoNordisk Foundation grant and Indian Institute of Science seed grants.
SB was funded by the Swedish Research Council, NovoNordisk Foundation, and the Swedish Diabetes Foundation.
MGP was supported by the University of Padova (SID project 2017; PROACTIVE 2018).



\end{document}